\documentclass{aastex702}
\shorttitle{Radial-Velocity Error in NOVAS Epoch Propagation}
\shortauthors{M. Kretlow}
\begin{document}
\title{A Radial-Velocity Error in NOVAS Stellar Epoch Propagation}
\author{M.~Kretlow}
\email{mike@kretlow.de}
\affiliation{German Center for Astrophysics (DZA), Postplatz 1, 02826 G\"orlitz, Germany}
\affiliation{Instituto de Astrof\'isica de Andaluc\'ia (IAA-CSIC), Glorieta de la Astronom\'ia s/n, 18008 Granada, Spain}

\begin{abstract}
Star catalogs such as Gaia list each star's position at a reference date and its motion; astronomical software uses them to compute positions at other dates. The widely used US Naval Observatory library NOVAS (C and Fortran 3.1) and its fork SuperNOVAS (1.5.0, 1.7.2 and 1.8.0) mishandle a small light-travel-time effect for stars moving toward or away from us. They correctly convert the catalog motion into the star's true motion, but apply it over the time elapsed at the observer instead of at the star. Stars with radial velocity $v_r$ therefore drift too fast or too slow by a fraction $v_r/c$ of their proper motion. The IAU SOFA library is not affected. For an example star with moderate motion, the error is 0.05 mas over 20 years, below typical Gaia uncertainties; for Barnard's Star however it reaches 38 mas in 10 years.
\end{abstract}


\section{Introduction}

Star positions accurate to a few milliarcseconds (mas) or better are needed, e.g., to predict stellar occultations by asteroids. Catalogs such as Gaia \citep{Vallenari23} give each star's position at a reference date (J2016.0 for Gaia DR3), its proper motion (angular drift per year), its parallax (giving its distance) and its radial velocity $v_r$ (line-of-sight speed, positive when receding). The position at another date is computed (``propagated'') by standard libraries: the IAU Standards of Fundamental Astronomy (SOFA; \citealt{SOFA}), the US Naval Observatory's NOVAS 3.1 \citep{Bangert11,Kaplan11}, and its maintained fork SuperNOVAS \citep{Kovacs26}. Many programs use them internally. This note reports an error in NOVAS and SuperNOVAS for stars with nonzero radial velocity.

\section{What a catalog proper motion means}

Because the light-travel time from a moving star changes, the motion we observe differs slightly from its motion through space. Light emitted by a receding star during one year reaches us over slightly more than one year, so its observed proper motion is smaller than its true one by the factor $1-v_r/c$; for an approaching star it is larger. Catalog proper motions are these observed rates, per year of the observer's time \citep{BL14}, as SOFA documents for its inputs \citep{SOFA}. A correct program must therefore return, at the catalog date, exactly the proper motion it was given; the star's changing distance (perspective effects) alters the rate only later. This gives a test needing no reference software: propagate a star slightly forward and backward and compare the resulting rate with the input.

\section{Tests}

The synthetic test star, moving like Barnard's Star, had RA 120$^\circ$, Dec 0$^\circ$, eastward proper motion 10,000 mas yr$^{-1}$ and parallax 500 mas. SOFA returns the input rate, whereas NOVAS and SuperNOVAS return it multiplied by $k=(1-v_r/c)^{-1}$ (Table~\ref{tab:results}a). This holds for steps of 0.001--0.1 yr, smaller proper motions and three further sky positions. NOVAS Fortran and the propagation step of NOVAS apparent-place calculations show the same error.

To measure the size of the error, 208 synthetic stars were propagated over eight intervals between $-100$ and $+100$ yr from J2000.0. Eight were chosen to probe edge cases: positions near the poles and at RA 360$^\circ$, a motionless star, zero and negative parallax, and fast nearby stars (proper-motion components up to 10,000 mas yr$^{-1}$, radial velocities up to 300 km s$^{-1}$). The other 200 were random: uniform over the sky, proper-motion components uniform within $\pm$1,000 mas yr$^{-1}$, distances log-uniform from 1 to 1,000 pc and radial velocities uniform within $\pm$300 km s$^{-1}$. This stress test does not model real stars. Excluding 16 cases with invalid parallax, NOVAS and SOFA differ by more than 0.1 mas in 1,369 of 1,648 cases and by more than 1 mas in 984 (median 3.575 mas, maximum 415.879 mas).

\begin{deluxetable}{lrrrr}
\tablecaption{Test results and occultation examples\label{tab:results}}
\tablehead{\multicolumn{5}{c}{(a) Proper motion returned at the catalog date (mas yr$^{-1}$)} \\
\colhead{RV (km s$^{-1}$)} & \colhead{Input} & \colhead{SOFA C 2023} & \colhead{NOVAS C 3.1} & \colhead{SuperNOVAS C 1.7.2}}
\startdata
$-110$ & 10000 & 9999.999996 & 9996.332141 & 9996.332138 \\
0 & 10000 & 10000.000001 & 10000.000004 & 10000.000004 \\
$+110$ & 10000 & 10000.000001 & 10003.670555 & 10003.670555 \\
\hline
\multicolumn{5}{c}{(b) Gaia star propagated from J2016.0 to J2036.0; proper motion 25 mas yr$^{-1}$} \\
\multicolumn{2}{l}{Occulting body} & \colhead{Distance (au)} & \multicolumn{2}{r}{Shadow shift (km)} \\
\multicolumn{2}{l}{Near-Earth object} & 0.1 & \multicolumn{2}{r}{0.00363} \\
\multicolumn{2}{l}{Main-belt asteroid} & 2 & \multicolumn{2}{r}{0.0726} \\
\multicolumn{2}{l}{Trans-Neptunian object} & 40 & \multicolumn{2}{r}{1.45} \\
\enddata
\tablecomments{(a) Parallax 500 mas; rates from positions at $\pm$0.01 yr. (b) Parallax 10 mas, RV $+30$ km s$^{-1}$; SuperNOVAS--SOFA difference 0.05004 mas; shift perpendicular to the shadow's motion; assumed distances from Earth.}
\end{deluxetable}

\section{Cause and correction}

The NOVAS routine \texttt{transform\_cat} converts the observed proper motion and radial velocity into the star's true velocity by multiplying by $k$. This is correct \citep[Eq.~18]{BL14}, and SOFA uses an equivalent factor. The error is the next step: NOVAS multiplies this true velocity by the time elapsed at the observer, whereas a true velocity applies over the time elapsed at the star, which differs by the factor $1+v_r/c$. Correcting one step but not the other leaves a first-order error, growing in proportion to the elapsed time $\Delta t$: about $\mu\,\Delta t\,|v_r|/c$ for proper motion $\mu$; treated consistently, light-time effects are far smaller (second order in $\Delta t$; \citealt{BL14}).

A simple re-implementation of the NOVAS step (straight-line motion, velocity multiplied by $k$) reproduces both NOVAS and SuperNOVAS 1.7.2 within $1.3\times10^{-6}$ mas on the synthetic stars, differing from SOFA by up to about 416 mas. Using the time elapsed at the star instead reproduces SOFA to 2.25 mas, and adding SOFA's small relativistic radial-velocity correction \citep{Stumpff85} to $4\times10^{-7}$ mas.

SuperNOVAS 1.8.0 positions agree with 1.7.2 within $3\times10^{-9}$ mas, so the error remains. After the issue was reported, the SuperNOVAS maintainer merged a fix (pull request \#404, for version 1.8.1) that matches SOFA within 0.012 mas for Barnard's Star over 10 yr. It does not reach users of NOVAS 3.1 or programs built on it, whom this note is intended to inform. They can set $k=1$ in \texttt{transform\_cat} and \texttt{starvectors}; differences from SOFA then stay below $10^{-3}$ mas for 1,000 mas yr$^{-1}$, parallax 100 mas, 100 km s$^{-1}$ and 20 yr (up to 1.16 mas in extreme synthetic cases). Alternatively, setting the radial velocity to zero avoids the error but loses the perspective effects; this is the smaller error only for intervals shorter than the star's light-travel time (6 yr for Barnard's Star).

\section{Practical impact}

In occultation predictions, a 1 mas error in the star's position moves the shadow of a body at 1 au by about 0.725 km. Consider a Gaia J2016.0 position \citep{Lindegren21} with proper motion 25 mas yr$^{-1}$, parallax 10 mas and radial velocity $+30$ km s$^{-1}$, propagated to J2036.0 to predict an occultation. SuperNOVAS and SOFA differ by 0.05004 mas, moving the shadow by 3.6 m for a near-Earth object at 0.1 au and 1.45 km for a trans-Neptunian object at 40 au (Table~\ref{tab:results}b).

Gaia's median proper-motion uncertainty, 0.02--0.03 mas yr$^{-1}$ at $G$=9--14 \citep{Lindegren21}, amounts to 0.4--0.6 mas over 20 yr, so for such stars the error is below the random catalog error. It is, however, systematic, grows with proper motion times radial velocity, and is largest for nearby fast stars: for Barnard's Star (10,393 mas yr$^{-1}$, $-$110.5 km s$^{-1}$; \citealt{Vallenari23}) it is 38 mas from J2016.0 to J2026.0 and 389 mas to J2116.0.

\section{Other software}

Skyfield 1.55 \citep{Rhodes19}, an independent pure-Python library whose star code follows NOVAS, fails the rate test, returning $k$ times the input; for Barnard's Star it differs from Astropy 8.0.3 \citep{Astropy22} by 38 mas over 10 yr. Astropy uses SOFA's routine (via ERFA) and passes. Wrappers of NOVAS C, such as NOVAS Py (USNO), inherit the error; further ports and wrappers on GitHub, in Go, Java, C++ and Rust, were not tested. NOVAS.jl 0.1.0, a pure Julia reimplementation rather than a wrapper, lacks working catalog propagation; its separate wrapper module, however, calls NOVAS C and so inherits the error.

\begin{acknowledgments}
Claude Opus 5.5 (Anthropic) was used to help write and debug the analysis code and to draft and edit parts of the manuscript text. The author checked all code, results, references and text, and takes full responsibility for the content. The author thanks the SuperNOVAS maintainer for the prompt response and fix.
\end{acknowledgments}

\software{NOVAS C3.1 and F3.1 (\href{https://aa.usno.navy.mil/software/novasc_intro}{https://\allowbreak aa.\allowbreak usno.\allowbreak navy.\allowbreak mil/\allowbreak software/\allowbreak novasc\_intro}, \href{https://aa.usno.navy.mil/software/novasf_intro}{https://\allowbreak aa.\allowbreak usno.\allowbreak navy.\allowbreak mil/\allowbreak software/\allowbreak novasf\_intro}); IAU SOFA, ANSI C and Fortran 77, Release 19, issued 2023-10-11 (\href{https://www.iausofa.org/current-software}{https://\allowbreak www.\allowbreak iausofa.\allowbreak org/\allowbreak current-software}); SuperNOVAS (\href{https://github.com/Sigmyne/SuperNOVAS}{https://\allowbreak github.\allowbreak com/\allowbreak Sigmyne/\allowbreak SuperNOVAS})}


\begin{thebibliography}{}
\bibitem[Astropy Collaboration et al.(2022)]{Astropy22} Astropy Collaboration, Price-Whelan, A.~M., Lim, P.~L., et al. 2022, ApJ, 935, 167
\bibitem[Bangert et al.(2011)]{Bangert11} Bangert, J., Puatua, W., Kaplan, G., et al. 2011, User's Guide to NOVAS Version C3.1 (Washington, DC: USNO)
\bibitem[Butkevich \& Lindegren(2014)]{BL14} Butkevich, A.~G., \& Lindegren, L. 2014, A\&A, 570, A62
\bibitem[Gaia Collaboration et al.(2023)]{Vallenari23} Gaia Collaboration, Vallenari, A., Brown, A.~G.~A., et al. 2023, A\&A, 674, A1
\bibitem[IAU SOFA Board(2023)]{SOFA} IAU SOFA Board. 2023, SOFA Software Collection, Release 19, issued 2023-10-11
\bibitem[Kaplan et al.(2011)]{Kaplan11} Kaplan, G., Bartlett, J., Monet, A., Bangert, J., \& Puatua, W. 2011, User's Guide to NOVAS Version F3.1 (Washington, DC: USNO)
\bibitem[Kov\'acs(2026)]{Kovacs26} Kov\'acs, A. 2026, Proc. SPIE, 14155, Software and Cyberinfrastructure for Astronomy IX, 1415533
\bibitem[Lindegren et al.(2021)]{Lindegren21} Lindegren, L., Klioner, S.~A., Hern\'andez, J., et al. 2021, A\&A, 649, A2
\bibitem[Rhodes(2019)]{Rhodes19} Rhodes, B. 2019, Skyfield, Astrophysics Source Code Library, ascl:1907.024
\bibitem[Stumpff(1985)]{Stumpff85} Stumpff, P. 1985, A\&A, 144, 232
\end{thebibliography}
\end{document}